\documentclass[%
 reprint,
 nofootinbib,
 amsmath,amssymb,
 aps,
 prd,
 floatfix,
 twocolumn,
 superscriptaddress,
]{revtex4-2}
\usepackage{graphicx}
\usepackage{xcolor}
\usepackage{orcidlink}
\usepackage{hyperref}
\hypersetup{colorlinks=true,citecolor=blue,linkcolor=blue,urlcolor=blue}
\graphicspath{{figs/}}

\begin{document}

\title{How BBN, the CMB and PTAs can constrain the QCD epoch in the early Universe}

\author{Osvaldo {\sc Ferreira}\orcidlink{0000-0002-6711-8308}}
\email{osvaldof@if.usp.br}
\affiliation{Instituto de F\'isica, Universidade de S\~ao Paulo, R. do Mat\~ao, 1371, S\~ao Paulo, Brazil, 05508-090}

\date{\today}


\begin{abstract}
A full determination of the equation of state (EoS) of the quantum chromodynamics (QCD) epoch of the early Universe requires a combined effort of theory and observations, since it depends on poorly known lepton flavor asymmetries.
Studies of the EoS and observational constraints on these asymmetries have so far progressed independently. In this work, we present a framework to bridge them and turn the bounds that Big Bang nucleosynthesis (BBN) and the cosmic microwave background (CMB) place on these asymmetries into constraints on the EoS. We show that for asymmetries up to a few times $10^{-2}$, where the BBN and CMB bounds are available, the EoS parameter $w=p/\varepsilon$ stays within
0.03 of its value without asymmetries. Moreover, if the signal in the NANOGrav 15-year dataset originated from a causal source in the early Universe, pulsar timing arrays (PTAs) may provide additional constraints. Our results suggest that the NANOGrav 15-year data weakly disfavor large electron--muon splittings, and that an SKA-era array could strengthen this result if the cosmological and astrophysical signals can be separated and the pulsar noise is well known. As neutrino transport calculations and PTA data improve, this framework can turn them into increasingly precise constraints on the QCD epoch.
\end{abstract}

\maketitle

\section{Introduction}%

Describing how matter evolved from the early Universe to the present requires knowing how quarks and gluons became confined into hadrons at the quantum chromodynamics (QCD) epoch, about $10^{-5}$\,s after the Big Bang. A central quantity for this early-Universe thermal evolution is the equation of state (EoS) of the cosmic plasma, i.e., the relation between its pressure $p$ and its energy density $\varepsilon$, which sets how fast the Universe expanded and cooled.
At the QCD epoch, it depends on the strong interactions and on the conserved charges of the plasma, which ultimately imply a sensitivity to the baryon and lepton asymmetries, i.e., the excesses of baryons over antibaryons and of leptons over antileptons.

The standard EoS of the QCD epoch \cite{Borsanyi:2013bia,HotQCD:2014kol,Saikawa:2018rcs} assumes that the lepton asymmetries are as small as the baryon asymmetry, of order $10^{-10}$, but observations do not require this. They limit the sum of the flavor asymmetries $\ell_\alpha$ ($\alpha=e,\mu,\tau$), but allow each of them to be orders
of magnitude larger than the baryon asymmetry if they nearly cancel each other \cite{Schwarz:2009ii,Domcke:2025jiy}. In that case, the conservation of electric charge, baryon number and lepton flavors forces large chemical potentials in
the plasma. They change its particle content and can even make pions condense
\cite{Wygas:2018otj,Middeldorf-Wygas:2020glx,Vovchenko:2020crk,Ferreira:2025zeu}. This uncertainty regarding the value of the flavor asymmetries therefore creates an uncertainty about the EoS of the QCD epoch.

Big Bang nucleosynthesis (BBN) and the cosmic microwave background (CMB) constrain these asymmetries through their effect on quantities such as 
the helium abundance and the energy density in
neutrinos. After the QCD epoch, the asymmetries are stored mainly in neutrinos, whose oscillations mix the flavors before the light elements form. Neutrino transport calculations turn the BBN and CMB data into bounds on the initial flavor asymmetries
\cite{Froustey:2021azz,Froustey:2024mgf,Domcke:2025lzg,Domcke:2025jiy}.

Pulsar timing arrays (PTAs) observe gravitational waves (GWs) at nanohertz frequencies, which entered the horizon during the QCD epoch. PTA collaborations have found evidence for a GW background at these frequencies
\cite{NANOGrav:2023gor,EPTA:2023fyk,Reardon:2023gzh,Xu:2023wog}. Its origin is not known, and it may come from supermassive black-hole binaries (SMBHBs) \cite{NANOGrav:2023hfp}, from cosmological sources \cite{NANOGrav:2023hvm,Ellis:2023oxs,Ghoshal:2025iil}, or from both. For a large class of cosmological sources that act before the QCD epoch, the low-frequency part of the spectrum, known as the causal tail
\cite{Caprini:2009fx,Cai:2019cdl,Hook:2020phx,Ghoshal:2026ros}, carries information on the EoS \cite{Franciolini:2023wjm}, including the effects of lepton asymmetries and pion condensation \cite{Ferreira:2026uzi}.

These observations have not yet been systematically connected to the EoS of the QCD epoch. Studies of lepton asymmetries at the QCD epoch compute the EoS for a few selected values of $\ell_\alpha$
\cite{Wygas:2018otj,Middeldorf-Wygas:2020glx,Vovchenko:2020crk,Gao:2021nwz,Gao:2024fhm,Formaggio:2025nde,DiClemente:2025awt,Gonin:2026tyu,Formaggio:2026zss}, and do not take the observational bounds on them into account.

In this work, we show how to translate the BBN and CMB bounds on $\ell_\alpha$ \cite{Domcke:2025lzg,Domcke:2025jiy} into
constraints on the equation of state parameter $w(T)=p/\varepsilon$. For PTA data we do the opposite, finding which asymmetries the GW spectrum favors through its dependence on $w(T)$. Here each $w(T)$ follows from QCD at given
asymmetries. As in studies of neutron stars \cite{Annala:2021gom} and heavy-ion collisions
\cite{JETSCAPE:2020shq,JETSCAPE:2020mzn}, we build a large ensemble of EoSs and confront it with observations. Each
flavor composition, a point in the plane of $\ell_e+\ell_\mu$ and $\ell_e-\ell_\mu$, gives one $w(T)$, so that bounds on the asymmetries become constraints on $w$, and vice versa. We compute the ensemble with lattice QCD where pions do not condense and with a hadron resonance gas where they do, for $|\ell_e+\ell_\mu|\leq1$ and $|\ell_e-\ell_\mu|\leq0.6$.

\begin{figure*}
    \centering
    \includegraphics[width=0.92\linewidth]{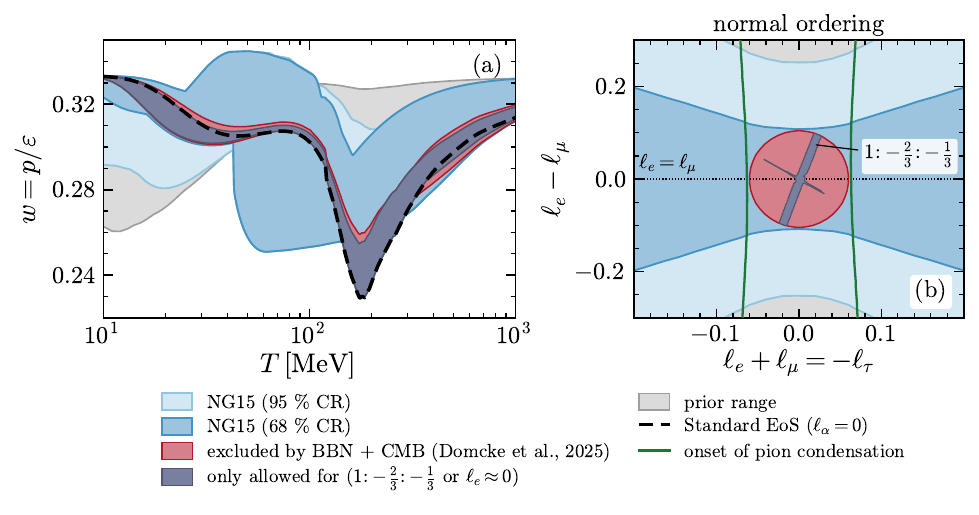}
    \caption{Constraints on the EoS of the QCD epoch at zero total lepton asymmetry, for the normal ordering of the
    neutrino masses. (a) $w=p/\varepsilon$ as a function of temperature. (b) Central part of the plane of flavor
    asymmetries, which in the ensemble extends up to $|\ell_e+\ell_\mu|=1$ and $|\ell_e-\ell_\mu|=0.6$. BBN and CMB constraints are available only inside the red disk, and the NANOGrav credible regions
    (CR), in blue, assume that the signal is a causal tail. Where BBN and CMB constraints are available, $w$ stays within 0.03 of
    the Standard EoS. In addition, the NANOGrav data weakly disfavor the most extreme $w(T)$.}
    \label{fig:headline}
\end{figure*}

We obtain the first constraints on the EoS of the QCD epoch from BBN and the CMB, and from PTA data (Fig.~\ref{fig:headline}). Where the BBN and CMB constraints have been computed, for asymmetries up to a few times $10^{-2}$, $w$ stays within 0.03 of the Standard EoS for both orderings. If the allowed directions on the lepton asymmetries plane were shown to trivially extend to higher asymmetries, they would select a narrow set of
EoSs, differing from the Standard EoS by $\sim 0.10$. On the GW side, the NANOGrav 15-year data slightly disfavor large electron--muon splittings combined with a small tau asymmetry. If a cosmological signal can be separated from the SMBHB background and the noise of the pulsars is well known, future PTAs will become more sensitive to these splittings.

\section{The equation of state with lepton flavor asymmetries}\label{sec:eos}%

If large total lepton asymmetries $L=\ell_e+\ell_\mu+\ell_\tau$ were generated before the electroweak transition, sphalerons would convert them into a baryon asymmetry much larger than the observed one~\cite{Domcke:2025lzg}. Moreover, even in more generic scenarios, BBN and the CMB require $|L|\lesssim0.03$ \cite{Domcke:2025jiy} for primordial lepton asymmetries. We therefore restrict our analysis to the $L=0$ case, but it is straightforward to extend it.

At zero total lepton asymmetry, we use the sum
$\ell_e+\ell_\mu=-\ell_\tau$ and the splitting $\ell_e-\ell_\mu$ to determine the EoS.  For each flavor, the asymmetry is the net number of
leptons per unit entropy,
\begin{equation}
  \ell_\alpha=\frac{n_{\alpha^-}-n_{\alpha^+}+n_{\nu_\alpha}-n_{\bar\nu_\alpha}}{s},
  \label{eq:ell}
\end{equation}
where $n_i$ is the number density of particle $i$ and $s$ the entropy density of the plasma. This ratio stays constant
during the QCD epoch and changes only when neutrinos start to oscillate, at $T\sim15$\,MeV
\cite{Domcke:2025lzg,Domcke:2025jiy}. We denote by $\ell_\alpha=0$ the Standard EoS, in which the three asymmetries vanish.

The two combinations change the EoS in different ways. At temperatures of order $150$\,MeV, taus are thermally suppressed and large tau asymmetries are balanced by $\ell_e+\ell_\mu$, which is carried partly by electrons and muons. The hadrons must then compensate the charge of the light charged leptons, which requires a charge chemical potential $\mu_Q$. When $|\mu_Q|$ reaches the pion mass, charged pions condense~\cite{Vovchenko:2020crk, Ferreira:2025zeu, Ferreira:2026uzi}. 
At fixed $\ell_\tau=-(\ell_e+\ell_\mu)$, a large splitting $\ell_e -\ell_\mu$ corresponds to having both a large $\ell_e$ and a large negative $\ell_\mu$. This implies large $|\mu_e|$ and $|\mu_\mu|$ chemical potentials and larger contributions to the total energy density from the lepton sector.  Close to the QCD crossover at about $150$\,MeV, this means increasing the number of relativistic leptons (with $w=\frac{1}{3}$), while at low temperatures of about $30$\,MeV, muons have become non-relativistic ($w\approx0$), which creates a lepton dip.

To compute the EoSs over the lepton asymmetries plane, we use a combination of lattice QCD, hadron resonance gas (HRG) and free gas models. At each temperature, the conservation of baryon number and of the three lepton flavors, together with electric neutrality, fixes five chemical potentials, whose evolution with temperature is known as the cosmic trajectory~\cite{Schwarz:2009ii}. For QCD we use its
EoS at vanishing chemical potentials \cite{Saikawa:2018rcs} and the fourth-order lattice expansion in the chemical potentials above 30\,MeV \cite{Borsanyi:2013bia,HotQCD:2014kol,DiClemente:2025awt}, as in
Ref.~\cite{Formaggio:2025nde}. Below 30\,MeV and when pions condense, we use the HRG model of Thermal-FIST
\cite{Vovchenko:2019pjl,Vovchenko:2020crk}. The lepton sector is described by a gas of free relativistic particles. This gives 140 EoSs, one $w(T)$ for each flavor
composition of our grid (Appendix~\ref{app:eos}), and the light grey band of Fig.~\ref{fig:headline}a shows the full ensemble.

Our ensemble covers $|\ell_e+\ell_\mu|\leq1$ and $|\ell_e-\ell_\mu|\leq0.6$, allowing us to fully explore the current constraining power of both PTA and the BBN and CMB constraints. Compared to the available BBN and CMB bounds, along each axis, this is about 17 times wider in $|\ell_e+\ell_\mu|$ and about 6 times wider in $|\ell_e-\ell_\mu|$ (see Appendix~\ref{app:priors} for more details on the priors). Moreover, along $\ell_e+\ell_\mu$ the effect of the asymmetries saturates where PTAs are sensitive. The peak of $w$ at the end of pion
condensation becomes steady at $\simeq0.34$ for $|\ell_\tau|\gtrsim0.6$, with NANOGrav likelihoods becoming flat and therefore uninformative in this region. Finally, the largest asymmetries are predicted by Affleck--Dine scenarios, which give $|\ell_\alpha|\sim10^{-3}$--$10^{-1}$ at
$L=0$ \cite{Akita:2025zvq} and at most $|\ell_\alpha|\sim 1$ otherwise \cite{Casas:1997gx,Kawasaki:2002hq}.

\section{BBN and CMB constraints}%

Although BBN and the CMB probe later times, they constrain the lepton flavor asymmetries at the QCD epoch, because
these asymmetries set the initial conditions for neutrino transport calculations. If an asymmetry in electron neutrinos survives until BBN, it changes the ratio of neutrons to protons and thus the mass fraction of helium, $Y_P$. The asymmetries also increase the energy density in neutrinos, measured by the effective number of neutrino species, $N_{\rm eff}$. Refs.~\cite{Domcke:2025lzg,Domcke:2025jiy} follow
the neutrino evolution from 20\,MeV, including oscillations and collisions, and compare the predicted $Y_P$ and $N_{\rm eff}$
with observations. Each composition of initial asymmetries corresponds to one EoS, and predicts different values for $Y_P$ and
$N_{\rm eff}$. We exclude a composition, together with its EoS, if its $\chi^2$ exceeds the minimum by more than
5.99, the 95\,\% limit for two parameters (Appendix~\ref{app:bbn}).

BBN and the CMB allow only narrow directions in the region of the flavor asymmetries plane where neutrino transport calculations are available (Fig.~\ref{fig:headline}b). It extends up to
$|\ell_e+\ell_\mu|=0.06$ and $|\ell_e-\ell_\mu|=0.10$, and the main allowed direction is
$\ell_e:\ell_\mu:\ell_\tau\approx1:-\tfrac23:-\tfrac13$ for the normal ordering of the neutrino masses and
$\approx1:-1:0$ for the inverted one (Fig.~\ref{fig:IH}). There is also a thin allowed region around $\ell_e\approx0$.

The allowed EoSs are shown as a purple band in Fig.~\ref{fig:headline}a, and differ from the Standard EoS by at most 0.03 in $w$, for both mass orderings, with the largest difference close to the QCD transition. Since the region ends just below the onset of pion condensation, these constraints were obtained with the EoSs that use lattice QCD. These results are therefore very robust against model dependencies. Along the main allowed directions, the splitting is much larger than the tau asymmetry, so the EoS changes mainly through the leptons. The purple band largely overlaps with the excluded region (red band) in Fig.~\ref{fig:headline}a, and only a thin band is fully excluded. This occurs because BBN and the CMB respond to the neutrino asymmetries that survive oscillations, not directly to $w$. The same $w$ can therefore be allowed for one flavor composition and excluded for another, which is why Figs.~\ref{fig:headline}a and~\ref{fig:headline}b should be read together.

Extending the BBN and CMB calculations to larger asymmetries would constrain the region where the EoS changes the most. If
the main allowed directions continued to asymmetries three times larger, they would contain EoSs that differ from the
Standard EoS by 0.08, for both orderings, and along the normal-ordering direction pions would condense just beyond
that point (Fig.~\ref{fig:extension}, Appendix~\ref{app:extension}). Since full
neutrino transport shows that the likelihood does not always decrease as the asymmetries grow \cite{Froustey:2024mgf}, this possibility 
remains to be verified. As we discuss next, PTAs can be a complementary probe of these larger asymmetries.


\section{PTA constraints}

\subsection{The causal tail}%

The causal tail of a cosmological GW background probes the EoS without requiring the details of its source~\cite{Hook:2020phx}. Sources acting for a short time cannot correlate distances larger than the Hubble radius. Therefore, their low-frequency spectrum does not carry information from their generation and acquires a universal shape. If $w$ is constant while these waves enter the horizon, the GW energy density per logarithmic frequency, in units of the critical density, is given by~\cite{Hook:2020phx,Franciolini:2023wjm}
\begin{equation}
  \Omega_{\rm GW}(f)\propto f^{\,n},\qquad n=3+2\,\frac{3w-1}{3w+1},
  \label{eq:tilt}
\end{equation}
which gives the known $f^3$ in radiation domination \cite{Caprini:2009fx,Cai:2019cdl}. In the Standard EoS, the NANOGrav frequencies, 2--28\,nHz, entered the horizon between about 100\,MeV and 1\,GeV, so the relative power across the PTA band traces $w(T)$ through the QCD epoch.

Flavor asymmetries change both the slope of the causal tail and the relation between frequency and temperature. For each composition and associated $w(T)$, we compute the corresponding GW spectrum, with the source acting when the horizon corresponds to 250\,nHz today (Appendix~\ref{app:gw}). Neutrino oscillations eventually erase the asymmetries, and we model this by returning the plasma to the Standard EoS at a temperature $T_{\rm er}$ between 10 and 30\,MeV, over which we average. PTAs are more sensitive to the borders of the lepton flavor asymmetries plane, which change the EoS the most, in particular when the electron--muon splitting is largest. 
\begin{figure*}[t]
    \centering
    \includegraphics[width=0.92\linewidth]{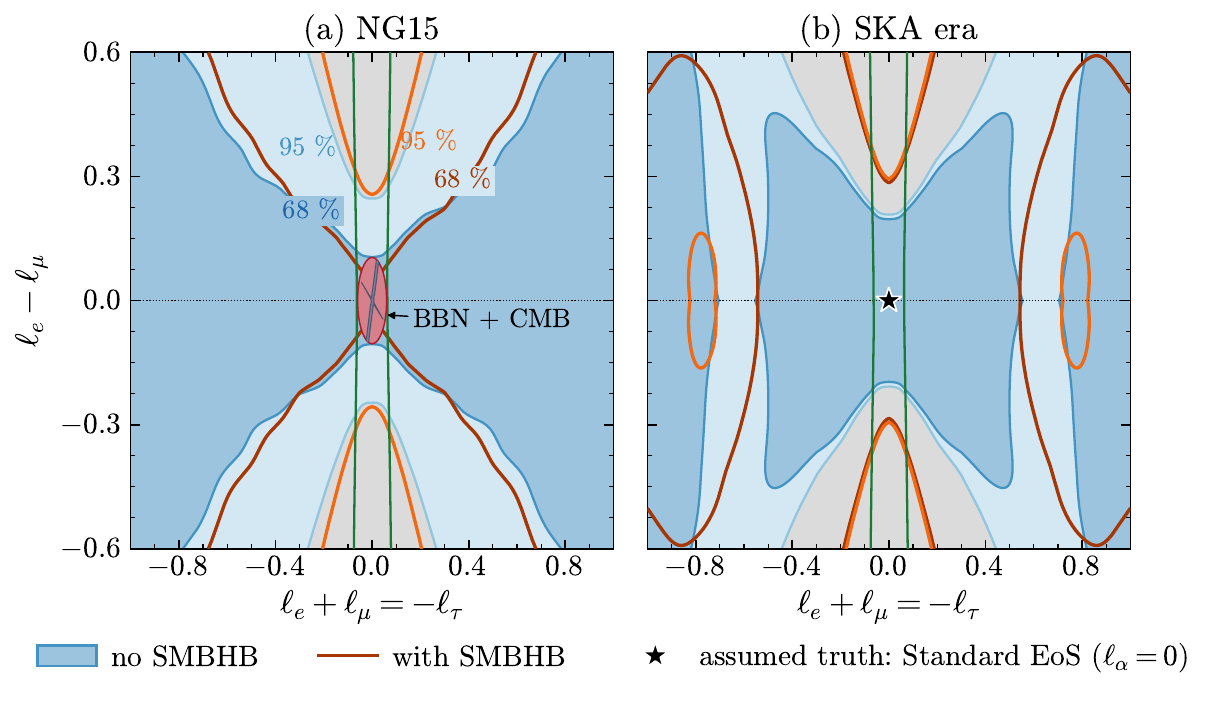}
    \caption{Credible regions of the flavor asymmetries from PTAs, for a uniform prior on the whole plane. (a)
    NANOGrav 15-year data (NG15). (b) Expected for an SKA-era array if the Standard EoS is true. For the orange lines, the simulated data also contain an SMBHB
    background. The grey areas lie outside the 95\,\% region, the green curves mark the onset of pion condensation, and
    the dotted line is $\ell_e=\ell_\mu$. Without an SMBHB
    background, the largest splittings make the data up to 3.7 times less probable than $\ell_\alpha=0$ for NANOGrav,
    and more than 500 times less probable for the SKA era.}
    \label{fig:pta}
\end{figure*}

\subsection{NANOGrav 15-year data}%
We confront the causal tail of each EoS in our ensemble with the NANOGrav 15-year data, while allowing for an SMBHB background,
\begin{equation}
  h^2\Omega_{\rm GW}(f)=A_{\rm CT}\,S(f;\ell_e,\ell_\mu,T_{\rm er})+h^2\Omega_{\rm BHB}(f),
  \label{eq:model}
\end{equation}
where $S$ is the shape of the tail, normalized at $f=1/{\rm yr}$, and $A_{\rm CT}$ its amplitude. $A_{\rm CT}$ is a free parameter, so the asymmetries act only through the shape of the spectrum. The SMBHB background is a power law with the prior that NANOGrav uses in its searches for new physics \cite{NANOGrav:2023hvm}. To show the effect of this background, we analyze the data both with and without it. Moreover, at this point, the NANOGrav dataset cannot provide strong enough evidence for particular flavor compositions or EoSs (see Appendix~\ref{app:robustness} for a discussion). However, it is instructive to investigate what it can currently tell us, setting the stage for the analysis of future datasets. 

The NANOGrav data disfavor large electron--muon splittings when the tau asymmetry is small
(Fig.~\ref{fig:pta}a). We quantify this preference of the data for given lepton flavor compositions using the Bayes factor $ B_0(\ell_e,\ell_\mu)=\mathcal L(\ell_i=0)/\mathcal L(\ell_e,\ell_\mu)$, where $\mathcal L$ is the probability of the data averaged over all other parameters. At $\ell_\tau=0$, the 95\,\% credible region contains splittings up to $|\ell_e-\ell_\mu|\simeq0.25$, with and without the SMBHB background. The NANOGrav data seem to prefer ($B_0\simeq2$) the low-frequency power produced by the drop of $w$ at the QCD transition. Larger splittings go in the opposite direction, moving $w$ towards $1/3$ through the QCD transition, removing up to 30\,\% of the power at 2\,nHz. Moreover, the data show weak evidence for
$\ell_i=0$ when compared to the largest splitting considered, 0.6. Without the background, $B_0=3.7$, i.e., the data are 3.7 times more probable without asymmetries. And this number drops to 1.8 with the SMBHB background.

Translated into the EoSs, our results in Fig.~\ref{fig:headline}a show that the NANOGrav data disfavor the most extreme $w(T)$ cases of the ensemble. The NANOGrav 95\,\% credible region does not reach the largest $w$ above $T\simeq150$\,MeV and the smallest below $T\simeq30$\,MeV, which are both features produced by large splittings. The Standard EoS lies inside the credible regions at all temperatures.

The main lesson from these results is that PTAs will be stronger when the change in $w$ is larger. This corresponds to the extremes of the ensemble, and in particular to large electron--muon splittings. Since neutrino transport calculations can instead be more easily performed for small lepton flavor asymmetries, the two probes are complementary.

\subsection{SKA forecast}%
To forecast the future constraining power of PTAs, we consider the proposed Square Kilometre Array (SKA), with 200 pulsars and an observation time of 20
years. Assuming that the standard case is true, i.e., all asymmetries vanish, we generate the expected spectrum without random noise, and analyze it as the NANOGrav data, with the intrinsic noise of the pulsars known (more details in Appendix~\ref{app:forecasts}).

If the Standard EoS is true, an SKA-era array could find strong evidence against the largest electron--muon splittings (Fig.~\ref{fig:pta}b). Without an SMBHB background and at $\ell_\tau=0$, the evidence would be at least moderate for splittings above about 0.25. For the largest splitting, 0.6, it would reach $\ln B_0\simeq6.3$, i.e., the data would be more than 500 times more probable without asymmetries, compared with $\ln B_0\simeq1.3$ for the NANOGrav data today. The tau
asymmetry alone is harder to constrain, because the spectrum is most sensitive to the shape of $w$ and the effect of pion condensation saturates at large $|\ell_\tau|$. For $\ell_e=\ell_\mu$, even the SKA-era array without an SMBHB background gives at most $\ln B_0\simeq1.9$.

A crucial step in increasing the sensitivity of future PTAs is improving how well the causal tail can be separated from the SMBHB background, and our knowledge of the pulsar noise. An SMBHB background at the mean of its prior reduces the largest $\ln B_0$ of the SKA era from 6.3 to 2.5. If each pulsar has an additional noise of unknown size, so that only correlations between pulsars carry information, it is at most 0.9 even without SMBHBs. The two signals, however, act in opposite directions at the lowest frequencies, where SMBHBs add power and the asymmetries remove it. Determining how much of the signal there is cosmological \cite{Kaiser:2022cma} is therefore a key step.

\section{Conclusions} 


We proposed a framework to translate currently available and future BBN, CMB and PTA information into constraints on the phenomenology of the QCD epoch in the early Universe, encoded in its EoS and associated lepton asymmetries. Because they depend on flavor asymmetries in different ways, these probes offer complementary information. PTAs are more sensitive to high asymmetries, which produce more pronounced effects on the shape of the EoS, while BBN and CMB constraints are associated with calculations that can be more easily performed for small asymmetries.

Our work paves the way for a multimessenger approach to the description of strongly interacting matter in the early Universe. We identify promising directions to improve the constraints on the QCD epoch. In the short term, extending neutrino transport calculations and their associated BBN and CMB constraints is likely the most accessible path. We notice, for example, that a small improvement would already provide constraints on the possibility of pion condensation in the normal ordering case (see Fig.~\ref{fig:headline} and Fig.~\ref{fig:extension} of Appendix~\ref{app:extension}). Moreover, lattice calculations at high isospin density and finite temperature \cite{Brandt:2017oyy,Brandt:2022hwy,Abbott:2023coj,Abbott:2024vhj,Brandt:2025ywy} would keep the QCD sector completely under control, eliminating the need for the use of effective models for part of the ensemble. In the long run, PTAs can become a valuable source of information, probing highly lepton-asymmetric 
cases and possibly also the regions allowed by BBN and the CMB. This will require the ability to separate the astrophysical and cosmological backgrounds and robust modeling of the pulsar noise.

Finally, we notice that a similar analysis can be applied to other GW backgrounds affected by the EoS, such as primordial GWs from inflation,
whose spectrum carries the imprint of the QCD epoch and of the lepton asymmetries at nanohertz frequencies
\cite{Seto:2003kc,Watanabe:2006qe,Saikawa:2018rcs,Hajkarim:2019csy,Giannini:2026akm}.

\begin{acknowledgments}
We acknowledge the use of the large language models
Claude Opus~5.1 and Claude Opus~5.5 (Anthropic) in the development of the code used in the analysis. All code changes were reviewed and validated by the author, who takes full responsibility for the results. This study was financed, in part, by the São Paulo Research Foundation (FAPESP), Brasil within the FAPESP Thematic Grant 2023/13749-1 and the postdoctoral fellowship with Process Number 2026/03908-3.
\end{acknowledgments}

\section*{Data availability}
The EoS ensemble, the PTA likelihoods and a notebook that reproduces all figures of this paper are publicly available
\cite{Ferreira:2026github}. The repository also contains the BBN and CMB results of
Refs.~\cite{Domcke:2025lzg,Domcke:2025jiy} in our variables. Other data and code supporting this study are available
from the author upon reasonable request.

\appendix

\section{Equation of state}\label{app:eos}%

\subsection{EoS ensemble}

To obtain the EoS for the cosmic plasma, one must impose the conservation of baryon number and of the three lepton flavor numbers, together with electric neutrality, at each temperature, from 20\,GeV down to 10\,MeV.
This fixes five chemical potentials, for baryon number ($\mu_B$), electric charge ($\mu_Q$) and the three lepton flavors, through
\begin{equation}
  \frac{n_B}{s}=b,\qquad n_Q=0,\qquad \frac{n_{L_\alpha}}{s}=\ell_\alpha \quad(\alpha=e,\mu,\tau),
\end{equation}
with $b=8.6\times10^{-11}$, $n_B$ and $n_Q$ the net densities of baryon number and charge, and $n_{L_\alpha}$ the
numerator of Eq.~\eqref{eq:ell}. The pressure is $p=p_{\rm SM}+\Delta p_{\ell\nu}+\Delta p_{\rm QCD}$, where
$p_{\rm SM}$ is the Standard-Model pressure at vanishing chemical potentials from Ref.~\cite{Saikawa:2018rcs}, which combines lattice QCD, a hadron resonance gas at low temperatures and perturbative results at high temperatures. It also includes the leading QED corrections for leptons and photons. $\Delta p_{\ell\nu}$ and $\Delta p_{\rm QCD}$ are the changes in the pressure of free leptons and of QCD due to the
chemical potentials. Between 30 and 700\,MeV we follow Ref.~\cite{Formaggio:2025nde} and describe $\Delta p_{\rm QCD}$ with a
fourth-order expansion in $\mu_B/T$ and $\mu_Q/T$, whose susceptibilities combine lattice results at 135--220\,MeV
with an ideal hadron resonance gas below. Above 700\,MeV we use free quarks. Below 30\,MeV, $\mu_B$ approaches the nucleon mass ($\mu_B/T\simeq65$ at 10\,MeV), making the lattice Taylor expansion unreliable, and we use the hadron resonance gas of Thermal-FIST \cite{Vovchenko:2019pjl}. Its susceptibilities agree with those of Ref.~\cite{Formaggio:2025nde} within 1\,\% at 30--60\,MeV. We interpolate smoothly between the pressures of the two descriptions and derive the entropy and densities from the result, ensuring that $s=\partial p/\partial T$ and $n=\partial p/\partial\mu$.

\begin{figure}
    \centering
    \includegraphics[width=\linewidth]{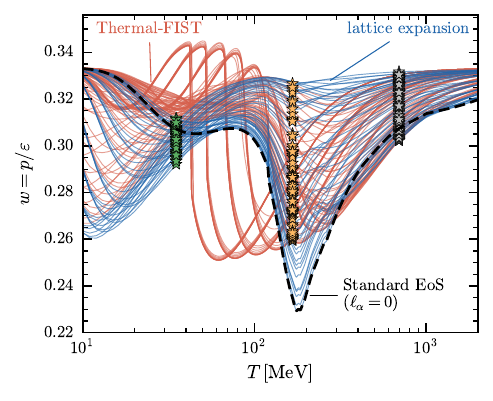}
    \caption{$w(T)$ of the computed flavor compositions with $\ell_e\pm\ell_\mu\geq0$ (the rest follows by symmetry),
    with (red) and without (blue) pion condensation. Stars mark the joins between Thermal-FIST and the
    lattice expansion at 30--40\,MeV (green) and 155--178\,MeV (orange), and between the lattice expansion and free
    quarks at 650--750\,MeV (grey). The descriptions are matched smoothly for all compositions.}
    \label{fig:eos}
\end{figure}

\begin{figure*}
    \centering
    \includegraphics[width=0.92\linewidth]{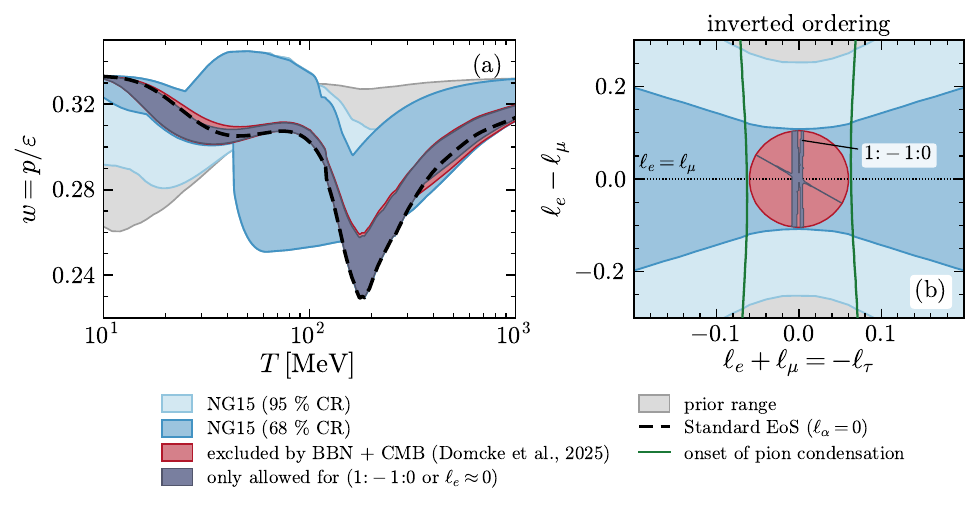}
    \caption{As Fig.~\ref{fig:headline}, for the inverted ordering of the neutrino masses. Only the BBN and CMB
    constraints change, and where they are available $w$ again stays within 0.03 of the Standard EoS.}
    \label{fig:IH}
\end{figure*}

\subsection{Pion condensation}%
We describe pion condensation with Thermal-FIST, which includes pion interactions through an effective mass
\cite{Vovchenko:2020crk}. A composition condenses if $|\mu_Q|\geq m_\pi$ somewhere below 160\,MeV, i.e., in the
hadronic phase. For these compositions, Thermal-FIST replaces the lattice expansion below 155\,MeV, and the two are
combined between 155 and 178\,MeV. We use only the change it predicts, $p_{\rm FIST}(\ell_\alpha)-p_{\rm
FIST}(\ell_\alpha=0)$. Using the full pressure changes the GW spectra by less than 1\,\%. An important caveat here is that Thermal-FIST is not a
first-principles calculation, and likely underestimates the peak of the speed of sound that lattice QCD finds in the condensed phase \cite{Brandt:2022hwy,Abbott:2023coj, Ferreira:2026uzi}. We notice that a larger peak would mean a larger shape change in $w$, increasing the constraining power of PTAs.

\subsection{Flavor grid}%
We cover the quadrant $0\leq\ell_e+\ell_\mu\leq1$, $0\leq\ell_e-\ell_\mu\leq0.6$ with a grid of $14\times10=140$
compositions, denser near the onset of condensation. For four of them, Thermal-FIST does not converge, and we obtain their $w(T)$ and GW spectra by linear interpolation between the neighboring compositions with the same $\ell_e+\ell_\mu$. The symmetries of Appendix~\ref{app:priors} fill the rest of the plane. Between grid points we interpolate the spectra with cubic polynomials. We tested this procedure by computing the spectrum directly at 225 additional compositions, which changed the NANOGrav log-likelihood by at most 0.02, leaving the credible regions and Bayes factors unchanged.

\section{BBN and CMB}\label{app:bbn}%
To use the results of Refs.~\cite{Domcke:2025lzg,Domcke:2025jiy}, we convert their initial neutrino degeneracy
parameters $\xi_\alpha=\mu_{\nu_\alpha}/T$ at 20\,MeV into flavor asymmetries with
\begin{equation}
  \frac{n_{L_\alpha}}{T^3}=\frac{\xi_\alpha}{6}+\frac{\xi_\alpha^3}{6\pi^2},\qquad
  \frac{s}{T^3}=\frac{s_{\rm SM}}{T^3}+\sum_\alpha\frac{\xi_\alpha^2}{6},
\end{equation}
where $s_{\rm SM}$ is the entropy density at $\ell_\alpha=0$. This includes the entropy of the degenerate neutrinos
and agrees with our trajectories at 20\,MeV. As in Ref.~\cite{Domcke:2025jiy}, we use $Y_P=0.245\pm0.003$
\cite{Aver:2020fon} and $N_{\rm eff}=2.99\pm0.17$ \cite{Planck:2018vyg}, and interpolate the predictions between grid
points.

We keep the frequentist criterion of Ref.~\cite{Domcke:2025jiy}, $\Delta\chi^2<5.99$, because the BBN and CMB
likelihood is available only on a grid of initial asymmetries. With a uniform prior on the computed region, the
allowed compositions contain 98\,\% of the posterior probability, so this criterion is close to a 95\,\% credible
region, and slightly more conservative. We do not use the more recent $N_{\rm eff}=2.81\pm0.12$
\cite{AtacamaCosmologyTelescope:2025nti,SPT-3G:2025bzu}, which would require a new analysis of the neutrino evolution
and of BBN.

Figure~\ref{fig:IH} shows the same constraints for the inverted ordering. The PTA regions do not depend on
the ordering, and only the BBN and CMB regions change. The main allowed direction, $\ell_e:\ell_\mu:\ell_\tau\approx1:-1:0$,
is a pure electron--muon splitting, along which pions never condense, and the EoSs it allows again stay within 0.03 of
the Standard EoS, with the largest difference close to the QCD transition.

\subsection{Beyond the computed region}\label{app:extension}%

\begin{figure*}
    \centering
    \includegraphics[width=0.8\linewidth]{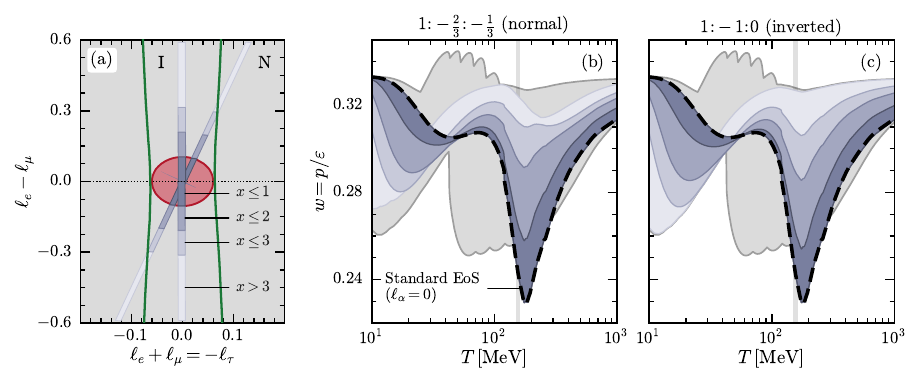}
    \caption{EoSs along the main directions allowed by BBN and the CMB, if these directions continued beyond the
    region where the constraints have been computed (red). (a) Directions for the normal (N) and inverted (I)
    ordering, continued with the same width, where $x$ is the length along each direction in units of the computed
    part ($x\leq1$). The green curves mark the onset of pion condensation, and the dotted line is $\ell_e=\ell_\mu$.
    (b, c) $w(T)$ along each direction, with the same shades as in (a), together with the whole ensemble (grey) and
    the QCD transition temperature (vertical band). Here the asymmetries
    are kept down to 10\,MeV, and no PTA data are used. Asymmetries three times larger than those computed would
    already reach EoSs that differ from the Standard EoS by 0.08.}
    \label{fig:extension}
\end{figure*}

An interesting exercise is to ask what can be said about the BBN and CMB constraints if the main allowed directions are shown to trivially extend beyond the computed region. Figure~\ref{fig:extension} shows which EoSs would be within reach of such constraints. Each direction is a straight band through $\ell_\alpha=0$, about 0.01
wide, which we continue with the same width to the edge of the ensemble. We denote by $x$ the number of times the original region was multiplied. For both orderings, the largest difference from the Standard EoS grows from 0.03 at $x=1$ to 0.06, 0.08 and 0.09 at
$x=2$, 3 and 4. It then saturates at 0.09 (normal) and 0.10 (inverted ordering) at the edge of the ensemble, $x\simeq6$, close to the largest difference in the whole ensemble, 0.10. Along both directions the splitting is much
larger than the tau asymmetry, so these EoSs change mainly through the leptons. In the case of normal ordering, pion condensation would be allowed for $x\gtrsim3.2$
($|\ell_\tau|\gtrsim0.07$). Along the inverted-ordering direction pion condensation would remain excluded.

Caution should be taken with this extension, since other quantities may be affected. For example, along the normal-ordering direction, $N_{\rm eff}$ grows from 3.04 at $\ell_\alpha=0$ to 3.20 at $x=1$. If this growth persisted, the direction would be excluded for $x\gtrsim1.5$. Along the inverted-ordering direction, however, $N_{\rm eff}$ stays close to 3.05 up to $x=1$, so a similar reasoning does not apply.

\section{GW spectrum}\label{app:gw}%
We build the scale factor from energy conservation, $d\ln a=-d\ln\varepsilon/[3(1+w)]$, and evolve the tensor modes
from the time when the source acts, as in Ref.~\cite{Franciolini:2023wjm}. The horizon then corresponds to 250\,nHz
and $T=4.6$--9.9\,GeV, depending on the composition. The calculation reproduces the slope of Eq.~\eqref{eq:tilt} and
Table~II of Ref.~\cite{Franciolini:2023wjm} to better than 1\,\%.

\section{NANOGrav likelihood, priors and credible regions}\label{app:priors}%

\subsection{Likelihood and symmetries}
For the NANOGrav 15-year data, we use the Hellings--Downs-correlated free spectrum (14 frequencies) and its kernel-density representation \cite{NANOGrav:2023gor,Lamb:2023jls}.

To reduce the computational cost, we compute only the quadrant $\ell_e\pm\ell_\mu\geq0$ and obtain the rest of the plane from two symmetries. Reversing all asymmetries flips every chemical potential and leaves $w(T)$, and therefore the GW spectrum, unchanged. Exchanging electrons and muons, $\ell_e-\ell_\mu\to-(\ell_e-\ell_\mu)$, is not an exact
symmetry, because of the muon mass, but it changes the spectrum by less than 1\,\%. Every likelihood is therefore even in $\ell_e+\ell_\mu$ and in $\ell_e-\ell_\mu$.

\subsection{Priors}
An important caveat when reading the PTA credible regions is their dependence on the priors. We use a uniform prior on the box $|\ell_e+\ell_\mu|\leq1$, $|\ell_e-\ell_\mu|\leq0.6$, which is also uniform in the
individual flavor asymmetries, since the map between them is linear. This choice does not affect the BBN and CMB constraints, which lie well inside the box. The NANOGrav likelihood, however, is nearly flat, so the prior matters.
For instance, at $\ell_\tau=0$ the 95\,\% region contains splittings up to 0.25 for our box, but only up to 0.15 for
$|\ell_e+\ell_\mu|\leq0.3$, $|\ell_e-\ell_\mu|\leq0.2$. A prior which is uniform in the logarithm of the size of the asymmetries can also change the regions. The cautious reading of the credible regions therefore is that they show where the posterior probability lies for a given prior, not necessarily how strongly the data disfavor a composition. For that we use the Bayes
factor $B_0$, which does not depend on the prior on the asymmetries. As a rule of thumb~\cite{Trotta:2008qt}, $\ln B_0$ below 1 indicates inconclusive, 1--2.5 weak, 2.5--5 moderate and above 5 strong evidence for
$\ell_\alpha=0$.

For the other parameters, the amplitude of the causal tail has a log-uniform prior, $\log_{10}A_{\rm
CT}\in[-10,-4]$, and $T_{\rm er}$ a uniform prior between 10 and 30\,MeV. The SMBHB background is a power law with the
``GWOnly-Ext'' Gaussian prior on its amplitude and spectral index \cite{NANOGrav:2023hvm,Mitridate:2023oar}. We
notice that our results show roughly no dependence on $T_{\rm er}$. Only for
the largest tau asymmetries, whose lowest NANOGrav frequencies entered the horizon at 15--25\,MeV, does fixing $T_{\rm er}$ change $\ln\mathcal L$ noticeably, and even then by at most 0.14.

\subsection{Credible regions}
At each grid point the likelihood is integrated directly over $A_{\rm CT}$, $T_{\rm er}$ and the SMBHB parameters, and $\ln\mathcal L$ is interpolated between grid points with
cubic splines. The 68 and 95\,\% credible regions are then the regions of highest posterior density on the full plane.

One technical difficulty appears where pions condense. There $\ln\mathcal L$ is so flat along $\ell_e+\ell_\mu$ that
small interpolation errors are enough to make the edge of the 68\,\% region oscillate. To avoid this artifact, we
smooth $\ln\mathcal L$ along $\ell_e+\ell_\mu$ in this region, with a Gaussian of width up to 0.06, before drawing the regions.

\subsection{Bands of $w(T)$}
The bands of Figs.~\ref{fig:headline}a and \ref{fig:IH}a contain the $w(T)$ of every composition inside the
corresponding region, for every $T_{\rm er}$. The prior range is the envelope over the whole box.

Between grid points we interpolate $w(T)$ linearly at fixed temperature. This fails for $w(T)$ that enter deep into the pion condensate,
$|\ell_e+\ell_\mu|\geq0.3$, because the peak of $w$ at the end of condensation moves with the asymmetry, and
averaging neighboring curves produces spurious double peaks. There, we first shift the curves in $\ln T$ so that
their peaks coincide.

\section{Robustness}\label{app:robustness}%
An important check is whether our conclusions depend on the data set and on the analysis choices. We computed the Bayes factor between free asymmetries
and $\ell_\alpha=0$ with dynesty \cite{Speagle:2019ivv} for NANOGrav with 14 or 30 frequencies, without the lowest
frequency and without Hellings--Downs correlations, and for IPTA DR2 and EPTA DR2. In all cases $\ln B$ lies between the modest values of
$-0.4$ and 0.1.

Finally, we notice that the support for a cosmological signal depends on the SMBHB prior. Adding a causal tail with
$\ell_\alpha=0$ to the SMBHB background is favored with the GWOnly-Ext prior ($\ln B=3.9$), as for other cosmological
sources \cite{NANOGrav:2023hvm}, but not with a broad SMBHB prior ($\ln B=-0.3$).

\section{Forecasts}\label{app:forecasts}%
To estimate what future PTAs can do, we fit mock spectra without random noise (Asimov data \cite{Cowan:2010js}),
generated for $\ell_\alpha=0$ and an amplitude close to the best fit to the NANOGrav data, $\log_{10}A_{\rm
CT}=-6.9$. For the mock data, we consider the cases with no background and with an SMBHB background at the mean of its prior. We analyze both with
the same priors as the NANOGrav data (Appendix~\ref{app:priors}).

We model two arrays with fastPTA \cite{Babak:2024yhu}. The first has NANOGrav's 67 pulsars with their published
noise \cite{NANOGrav:2023hde,NANOGrav:2023ctt} over 16 years (14 frequencies), and represents the current data. The
second is an SKA-era array of 200 pulsars observed every 14 days for 20 years with 100\,ns white noise \cite{Janssen:2014dka} (30
frequencies). For each array, the likelihood compares the logarithm of the spectrum with the mock data, frequency by
frequency,
\begin{equation}
  \ln\mathcal L_{\rm f}=-\frac12\sum_k\frac{(\ln\Omega_k-\ln\Omega_k^{\rm data})^2}{\sigma_k^2},
\end{equation}
where $\Omega_k$ is $\Omega_{\rm GW}$ at $f_k=k/T_{\rm obs}$ and $\sigma_k$ the expected uncertainty of
$\ln\Omega_k$.

An important ingredient is how well the noise of each pulsar is known. If it is known, $\sigma_k$ is the uncertainty
given by fastPTA. If an unknown noise per pulsar is fitted together with the signal, only the correlations between
pulsars carry information, and $\sigma_k$ grows. For the 16-year NANOGrav array, these two cases give $\sigma_k=0.28$
and 0.69 at the best-measured frequency, while the real data give 0.47, in between. We also checked that the exact
Gaussian likelihood gives similar values of $\ln B_0$ with an SMBHB background, and slightly larger ones without, so
our forecasts are slightly conservative.

The sensitivity grows considerably from the current array to the SKA era. Without an SMBHB background and with known
pulsar noise, the largest $\ln B_0$ is 0.5 for the 16-year NANOGrav array and 6.3 for the SKA era. An SMBHB background
at the mean of its prior reduces these values to 0.5 and 2.5, and with only cross-correlations the SKA-era value drops
to 0.9.

\bibliographystyle{apsrev4-2}
\bibliography{references}

\end{document}